\documentclass[subscriptcorrection,upint,varvw,barcolor=Goldenrod3,mathalfa=cal=euler,nobalance,hyphenate,nolists,nocopyright,nofoot]{asmejour} %

\usepackage{amsmath}
\usepackage{bm}
\usepackage{graphicx}
\usepackage{setspace}
\usepackage{cancel}
\usepackage{appendix}
\usepackage{wrapfig}
\usepackage{xspace}
\usepackage{longtable}
\usepackage{rotating}     
\usepackage{arydshln}
\usepackage{indentfirst}
\usepackage{float}
\usepackage{url}
\usepackage{array}
\usepackage{booktabs} 
\usepackage{enumitem}
\usepackage{algorithm}
\usepackage{algpseudocode}

\newcommand{\ignore}[1]{}

\newcommand{\bbm}{\begin{bmatrix}}
\newcommand{\ebm}{\end{bmatrix}}
\newcommand{\bma}[1]{\left[\begin{array}{#1}}
\newcommand{\ema}{\end{array}\right]}

\DeclareMathAlphabet{\mbf}{OT1}{ptm}{b}{n}
\newcommand{\mbs}[1]{{\boldsymbol{#1}}}

\def\fdotb{{\raisebox{-0.6ex}{ \kern0.2ex\raisebox{0.8ex}{\tiny $\hspace*{-1ex}\circ$}}}}

\def\fddotb{{\raisebox{-0.6ex}{ \kern0.2ex\raisebox{0.8ex}{\tiny $\hspace*{-1ex}\circ\circ$}}}}

\newcommand{\trans}{{\ensuremath{\mathsf{T}}}}

\newcommand{\beq}{\begin{equation}}
\newcommand{\eeq}{\end{equation}}
\newcommand{\bdis}{\begin{displaymath}}
\newcommand{\edis}{\end{displaymath}}
\newcommand{\beqarray}{\begin{eqnarray}}
\newcommand{\eeqarray}{\end{eqnarray}}
\newcommand{\beqarraynn}{\begin{eqnarray*}}
\newcommand{\eeqarraynn}{\end{eqnarray*}}

\hypersetup{%
	pdfauthor={Erik Lehner},
	pdftitle={ASME Lett Dyn Sys Ctrl Paper},
	pdfkeywords={Hard disk drives, data-driven control, controller optimization, controller synthesis, disturbance rejection},
	pdfsubject = {hard disk drive control},
}
\JourName{}

\makeatletter
\fancypagestyle{firstpage}{%
  \fancyhf{}%
  \fancyfoot[R]{\thepage}%
  \renewcommand{\headrulewidth}{0pt}%
  \renewcommand{\footrulewidth}{0pt}%
}
\fancypagestyle{fancy}{%
  \fancyhf{}%
  \fancyfoot[R]{\thepage}%
  \renewcommand{\headrulewidth}{0pt}%
  \renewcommand{\footrulewidth}{0pt}%
}
\makeatother
\begin{document}

\setlength{\abovedisplayskip}{5pt plus 1pt minus 1pt}
\setlength{\belowdisplayskip}{5pt plus 1pt minus 1pt}
\setlength{\abovedisplayshortskip}{3pt plus 1pt}
\setlength{\belowdisplayshortskip}{3pt plus 1pt}

\SetAuthorBlock{Erik A. Lehner \CorrespondingAuthor}{Department of Aerospace Engineering and Mechanics,\\
   University of Minnesota,\\
   Minneapolis, MN 55455, USA \\
   email: lehne050@umn.edu} 

\SetAuthorBlock{Ryan J. Caverly}{Associate Professor\\
    Department of Aerospace Engineering and Mechanics,\\
    University of Minnesota,\\
    Minneapolis, MN 55455, USA\\
    email: rcaverly@umn.edu}

\SetAuthorBlock{Bin Huang}{Seagate Technologies\\
    Shakopee, MN 55379, USA}

\SetAuthorBlock{Raye Sosseh}{Seagate Technologies\\
    Shakopee, MN 55379, USA}

\title{Data-Driven Model-Free Robust Performance Refinement of Dual-Stage Hard Disk Drive Controllers}


\begin{abstract}
This letter presents an algorithm for dual-stage hard disk drive (HDD) controller refinement using a data-driven, model-free zeroth-order framework. Specifically, the closed-loop sensitivity is iterated upon to approach and meet prescribed performance requirements through modification of the controller modes. Robust stability to actuator uncertainty is primarily enforced by a novel phase constraint on the factorized controller-plant system, while staying within feasible HDD actuator limits.
This refinement framework is tested using a benchmark dual-stage HDD data set in four distinct control refinement scenarios, where each test is performed 100 times in parallel to address the framework's stochasticity. 
Over all scenarios, an average of 13.75\% of these parallel trials achieved target convergence prior to reaching the prescribed terminal computation limits, which is indicative of the algorithm's ability to locate feasible refined controller design candidates. 
The results demonstrate that all successfully refined controllers meet their prescribed modified sensitivities, respectfully, and that the algorithm can adequately reallocate control effort with tuning as needed.
\end{abstract}

\date{Version \versionno, \today}

\maketitle

\fancypagestyle{plain}{%
  \fancyhf{}%
  \fancyfoot[R]{\thepage}%
  \renewcommand{\headrulewidth}{0pt}%
  \renewcommand{\footrulewidth}{0pt}%
}
\thispagestyle{plain}

\fancyhf{}
\fancyfoot[R]{\thepage}
\renewcommand{\headrulewidth}{0pt}
\renewcommand{\footrulewidth}{0pt}

\section{Introduction} \label{sec: introduction}
 
Hard disk drives (HDDs) are the dominant mass data storage solution, which has only accelerated with the storage needed to train large-language models and artificial intelligence (AI) software.
This increased demand for storage and the constant form factor of HDDs necessitate an increase in HDD data densities.
A limiting factor in determining the total data density of a HDD is the ability of the read/write mechanisms to maintain position and reject any disturbances during nominal use. These magnetic- and heat-driven read/write 'heads' are mounted at the tip of controllable actuator arms. In modern dual-stage HDDs, the voice-coil motor (VCM) governs the coarse motion of the arms
and the piezoelectric microactuator (PZT) provides fine motion compensation.

The exogenous disturbances acting on the HDD source from not only a HDD's surroundings during nominal operation, such as cooling fans or adjacent HDDs, but also internal turbulence, varying operating temperatures, and resultant uncertainties from actuator manufacturing tolerances. Many of these disturbances can be modeled as Gaussian white noise~\cite{chakraborty2022_disturbancemodel} and used to define stochastic performance metrics~\cite{caverly2023_dualstagemixed,chen2021_tristagedatadriven}. Furthermore, disturbance observers 
complement HDD read/write head positioning and
provide accurate disturbance estimates
~\cite{jia2009_distobserver}. However, these estimators are computationally demanding and are not implementable with standard HDD onboard processor capabilities.

HDD actuator track-following controllers have historically relied on model-based synthesis approaches with standard optimal and robustness metrics. For example, $\mathcal{H}_{\infty}$, $\mathcal{H}_{2}$, and mixed $\mathcal{H}_{2}-\mathcal{H}_{\infty}$ methodologies have been employed with convex and LMI-based formulations (applied to single-, dual-, and triple-stage HDDs) to provide guarantees of a global optimality with respect to the defined performance weighting~\cite{shim2004_mixedLMI, bagherieh2018_mixeddatadriven, caverly2023_dualstagemixed}. 
Robust control formulations, like $\mu$-synthesis via D-K iteration~\cite{young2003_musyn, huang2006_musyncomparison} and robust modifications to $\mathcal{H}_2$-synthesis~\cite{conway2007_robustdualstageh2} have be used to bound the effect of known uncertainty and guarantee robust disturbance rejection. The challenge with these model-based approaches is that they lack fidelity with respect to the actual drive response and robust formulations must account for large amounts of unmodeled dynamics, resulting in controllers that are either conservative or do not provide rigorous guarantees of robust stability and/or performance.
To solve the limitations of model-based control, alongside the growth of available computational resources, data-driven methods have leveraged full-fidelity frequency response data in single-~\cite{ wu2010_datadrivenlearningsingle}, dual-, and triple-stage~\cite{bagherieh2018_mixeddatadriven} HDD track-follow control. Directly using measured actuator data mitigates unmodeled dynamics, but many of these formulations have conservative constraints (e.g. $\mathcal{H}_{2}$, $\mathcal{H}_{\infty}$).

Iterative data-driven methods have also been introduced to handle more practical design requirements~\cite{karimi2017_robustconvexiter}. An advantage of the iterative framework is its ability to address nonlinear constraints, through successive linearization updates into the optimization algorithm without requiring a closed-form solution~\cite{bagherieh2018_mixeddatadriven, oddon2025_datadriveniterative}.
Data-driven methods go hand-in-hand with coprime factorizations,
which are applicable to both analytical transfer functions and sampled frequency data. These factorizations have been used to 1) directly enforce robust stability in the presence of HDD dynamic uncertainty and disturbances~\cite{zheng2010_hddcoprimefactorization}, and 2) seamlessly integrate $\mathcal{H}_2$ and $\mathcal{H}_\infty$ metrics~\cite{bagherieh2018_mixeddatadriven, oddon2025_datadriveniterative}.  
Other advanced parameterization techniques have been adapted for iterative, data-driven approaches. For example, a neural-network-based controller factorization framework has been applied to multi-stage HDD control syntheses and found success in lowering the total position error signal~\cite{muto2023_neuralnet}. Similarly, an application of a Youla-Kucera controller parameterization provides a mechanism to target desired frequency bands and assists with illustrating tradeoffs associated with the waterbed effect~\cite{hu2025_ykiterative}.
A practical advancement in this field has been the Robust Controller Bode (RCBode) plot methodology, which visualizes robust performance and stability boundaries of all individual controller outputs by projecting them as ``forbidden'' regions onto its respective Bode plot~\cite{ito2018_rcbodeinit, atsumi2025_rcbodeplot_tsa}. Though it provides intuitive feedback, this controller modification process requires a human-in-the-loop approach, which does not guarantee maximum performance.

While modern HDD track-follow controller syntheses are promising, they still face significant limitations. Traditional $\mathcal{H}_2$ and $\mathcal{H}_\infty$ performance metrics impose rigid norm boundaries that do not accommodate the nuanced sensitivity requirements desired by the HDD control engineer. Additionally, a limitation across virtually all methods in the literature is their reliance on human-in-the-loop tuning. Specifically, addressing instabilities via an RCBode plot requires manual filtering, Youla-Kucera parameterizations depend on trial-and-error weight selection, and neural network applications demand extensive hyperparameter tuning. Because of their reliance on intuition, they lack a systematic means to achieve the desired stability and performance characteristics.

To address these challenges, this letter introduces zeroth-order optimization~\cite{nesterov2017_randomZO, liu2020_ZOsurvey, ghadimi2013_firstandzerothorder} into a data-driven controller refinement methodology adapted for HDD track-follow control loops. The proposed approach directly optimizes targeted, frequency-specific sensitivity objectives from non-parametric frequency response data, inherently bypassing reliance on analytical gradient estimation, convex approximations, or weighting filters. To ensure robust stability during stochastic exploration, the plant-controller system is coprime-factorized and constrained by a novel frequency-domain phase and disk gain bounds across all heads based on Cauchy's Argument Principle. To address stochasticity, algorithmic logic and controller bounds are embedded to continuously assess step validity and ensure optimized solutions stay within practical, feasible HDD actuator bounds. The approach is validated in a benchmark dual-stage HDD environment, initializing with a conservative, robustly stabilizing model-based controller. 
The novel contributions of this work are summarized as 1) a model-free zeroth-order HDD track-following controller refinement methodology that integrates frequency-specific performance requirements while guaranteeing robust closed-loop stability through coprime-factorized frequency-based constraints with reduced conservatism; and 2) a validation of the proposed method on a benchmark dual-stage HDD across four test cases with distinct sensitivity refinement goals.

\section{Preliminaries}

\subsection{Notation}
Boldface capital letters denote matrices, boldface lowercase letters denote vectors, and simple letters denote scalars. The identity matrix and matrix of zeros are denoted as $\mathbf{1}$ and $\mathbf{0}$, respectively. The set $\mathbb{R}\mathcal{H}_{\infty}^{i \times j}$ contains all $i$-output, $j$-input real, rational, and stable transfer functions with finite $\mathcal{H}_{\infty}$-norm. The operator $|\cdot|_{\text{dB}}$ denotes magnitude in decibels. The operator $\angle_{\text{u}}(\cdot)$ denotes unwrapped phase.

\subsection{Zeroth-Order Optimization} \label{sec: zeroth order optimization}

Zeroth-order optimization is applicable to problems without analytical gradients available for computation, often referred to as `black-box problems'.
The objective function need not be convex within zeroth-order optimization. %
Through continuous iteration and update steps, the vector of optimization parameters evolves towards a solution as follows.

Define $\mbs{\theta} \in \mathbb{R}^{n_{\theta}}$ as the vector of optimization parameters, where $n_{\theta}$ is the number of parameters, and let $f(\mbs{\theta}): \mathbb{R}^{n_{\theta}} \to \mathbb{R}$ be the objective (cost) function. To estimate the gradient of this function $f$, the central point difference directional gradient is used as
\begin{equation} \label{eqn: grad est}
    \hat{\nabla} f(\mbs{\theta}) = \frac{f(\mbs{\theta} + \epsilon \mbs{\xi}) - f(\mbs{\theta} - \epsilon \mbs{\xi})}{2 \epsilon},
\end{equation} 
where $\epsilon > 0$ is a tunable scalar exploration step variable and is dependent on the relative scale of the parameters in $\mbs{\theta}$, and $\mbs{\xi} \in \mathbb{R}^{n_{\theta}}$ is a random vector of normal distribution, $\mbs{\xi} \sim \mathcal{N}(\mathbf{0},\mathbf{1})$.

The point update step at iteration $k$ is formulated as
\begin{equation} \label{eqn: step update}
    \mbs{\theta}_{k+1} = \mbs{\theta}_{k} - \alpha \hat{\nabla}f(\mbs{\theta}_{k}) \mbs{\xi},
\end{equation}
where $\alpha > 0$ is the scalar iteration `learning rate,' or step size, which is designed similarly to the exploration step size $\epsilon$.

This iteration evolves the optimization parameters $\mbs{\theta}$ such that the solution converges to a local minimum of the cost function $f$. The stopping condition is commonly chosen as either at a maximum number of iterations or when the change in parameter $\mbs{\theta}$ is below a design tolerance.
Due to the use of zeroth-order optimization with non-convex cost functions, there is no guarantee of reaching a globally optimal solution. Furthermore, the stochasticity of the exploration step allows for a greater solution space to be explored, but at the cost of high variability in its convergence rate. Further details on zeroth-order optimization are provided in~\cite{nesterov2017_randomZO, liu2020_ZOsurvey, ghadimi2013_firstandzerothorder}.

\subsection{Coprime Factorization} \label{sec: coprime factorization}
Right and left coprime factorizations of state-space systems have long been used in robust control theory~\cite{mcfarlane1990_robustcoprime,vidyasagar2002_nonlinearsystems}. A continuous-time right coprime factorization of the controllable transfer matrix $\mathbf{G}(s) \in \mathbb{R}^{n \times 1}(s)$ is formulated as 
$\mathbf{G}(s) = \mathbf{N}(s) M^{-1}(s)$, 
where $\mathbf{N}(s) \in \mathbb{R}\mathcal{H}_{\infty}^{n \times 1}$ and $M(s) \in \mathbb{R}\mathcal{H}_{\infty}^{1 \times 1}$. A continuous-time left coprime factorization of the observable transfer matrix $\mathbf{G}(s) \in \mathbb{R}^{1 \times n}(s)$ is formulated as
$\mathbf{G}(s) = M^{-1}(s)\mathbf{N}(s)$, 
where $\mathbf{N}(s) \in \mathbb{R}\mathcal{H}_{\infty}^{1 \times n}$ and $M(s) \in \mathbb{R}\mathcal{H}_{\infty}^{1 \times 1}$. If a transfer function, or square transfer matrix, has a right coprime factorization, then it has a left coprime factorization by duality.  
Coprime factorizations extend to discrete-time and frequency-response representations equally. 

\subsection{Problem Statement}

This letter focuses on the track-follow control of dual-stage HDDs. The plant is defined by discretely sampled frequency response data across multiple HDD heads. The VCM and PZT actuator frequency response data are given by $G_{\text{vcm},\ell}(\omega) \in \mathbb{C}^{1 \times 1}$ and $G_{\text{pzt},\ell}(\omega) \in \mathbb{C}^{1 \times 1}$ for $\ell \in n_{\text{h}}$, respectively, where $n_{\text{h}}$ is the number of HDD heads evaluated. The overall, non-parametric HDD actuator plant data is then defined by $\mathbf{G}_{\ell}(\omega) =\bbm G_{\text{vcm},\ell}(\omega) \ G_{\text{pzt},\ell}(\omega)\ebm$, and thus the discrete state-space controller is defined by $\mathbf{K}(z) = \bbm K_{\text{vcm}}(z) \ K_{\text{pzt}}(z)\ebm^{\trans} \in \mathbb{C}^{2 \times 1}$. The controller is parameterized by the design vector $\mbs{\theta}$, which contains its vectorized real and imaginary components of the normalized poles and zeros, and DC gains of $\mathbf{K}(z)$. Although other controller parameterizations are possible, this choice minimizes scaling issues in the entries of $\mbs{\theta}$. The closed-loop sensitivity is
$S_{\ell}(\omega) = \frac{1}{1+\mathbf{G}_{\ell}(\omega)\mathbf{K}(e^{j\omega T_{\text{s}}})}$, where $T_{\text{s}}$ is the discrete sampling time.

The main objective of this framework is to start from an initial robustly stabilizing controller $\mathbf{K}(z)$ and then refine the controller's performance while maintaining robust stability. This involves solving for $\mbs{\theta}$ that minimizes the sensitivity response $S_{\ell}(\omega)$ above a desired sensitivity $S_{\text{des}}(\omega)$ for all $\ell$, while enforcing a maximum sensitivity soft constraint $S_{\text{max}}(\omega)$, and maximum controller gains, $|\mathbf{K}(e^{j\omega T_{\text{s}}})|_{\text{dB}} \leq \mathbf{K}_{\text{max}}(\omega) = \bbm K_{\text{max,vcm}}(\omega) & K_{\text{max,pzt}}(\omega) \ebm^{\trans}$, and ensuring the closed-loop system remains robustly stable. The desired sensitivity, the maximum sensitivity constraint, and the maximum controller gain constraint are all defined in the frequency domain and need not be representable by transfer functions. The methodology used to achieve this is described in detail in Section~\ref{sec:Methodology}.

\section{Methodology and Algorithm Design} \label{sec:Methodology}

\subsection{Controller Initialization} \label{sec: controller initialization}
This letter focuses on iteratively refining upon the performance of an initial controller.
The initial controller must be robustly stabilizing, as robust stability is maintained across iterations; therefore, it can be designed using any model-based or data-driven methodology without initially needing to satisfy stringent performance metrics.
As zeroth-order optimization is a gradient-free algorithm with (generally) a non-convex objective (Section~\ref{sec: zeroth order optimization}), its convergence rate scales with initial controller parameter dimension. Moreover, it directly governs the local optimum and total iteration count required for convergence.
In this work, a conservative, model-based, and robustly stabilizing $\mu$-synthesis controller is used for one-time initialization, whereas all subsequent refinement is model-free.

\subsection{Cost Function Design and Optimization Integration} \label{sec: cost function and optimization}

A cost function metric for closed-loop performance is defined by choosing a baseline/desired sensitivity $S_{\text{des}}(\omega)$.
The averaged decibel gain response of the initial controller's closed-loop sensitivity over all heads suffices for the baseline requirement, as this is a known achievable sensitivity.
The sensitivity cost function, $f_{\text{d}}$, is constructed as the decibel difference at each discrete frequency $\omega_i \in \Omega = \{\omega_1, \omega_2, \dots, \omega_{N_\Omega}\} \subset \mathbb{R}_{>0}$, and represented by
{%
\begin{equation} \label{eqn: cost sens db diff}
    f_{\text{d}}(\theta_{k}) = \frac{1}{2 T_{\text{s}} n_{\text{h}}} \sum_{\ell \in n_{\text{h}}} \sum_{\omega_{i} \in \Omega}  \Big(W(\omega_i)S_{\text{err}, \ell}(\omega_i,\theta_k)\Big),
\end{equation}%
}%
where $S_{\text{err},\ell}(\omega_i,\theta_k) = \max(0,|S_{\ell}(\mbs{\omega}_{i},\theta_k)|_{\text{dB}} - S_{\text{des}}(\omega_{i}))$, $\mbs{\theta}_k$ is the vector of controller parameters at iteration $k$, $S_{\text{des}}(\omega_i)\in \mathbb{R}$ is the desired sensitivity gain evaluated at $\omega_i$, and $S_{\ell}(\omega_i,\mbs{\theta}_k)\in \mathbb{C}$ is the sensitivity response of head $\ell$ evaluated at $\omega_i$ and controller parameter $\mbs{\theta}_k$. The function $W(\omega_i)\in \mathbb{R}$ is a scalar weight on the cost $f_{\text{d}}$ defined at each $\omega_i$. The scale of $W(\omega_i)$ directly affects the choice of zeroth-order optimization parameters $\alpha$ and $\epsilon$, which is discussed later in this section.

A maximum sensitivity, $S_{\text{max}}(\omega)$, is to be enforced to prevent large gains in the sensitivity response.
To mitigate infeasibility issues, the maximum sensitivity is imposed as a soft constraint, in which a cost is associated with its violation at any frequency. The violation function of this soft constraint is chosen as $\Delta_{\text{v},\ell}(\omega_i,\mbs{\theta}_k) = \max(0,|S_{\ell}(\omega_i,\mbs{\theta}_k)|_{\text{dB}}-S_{\text{max}}(\omega_i))$, where $S_{\text{max}}(\omega_i)\in \mathbb{R}$ is the maximum sensitivity decibel gain response evaluated at frequency $\omega_i$. The scalar cost associated with this violation is calculated as
\begin{equation} \label{eqn: cost sens max}
    \begin{aligned}
        f_{\text{v}}(\theta_{k}) = \frac{1}{2 T_{\text{s}}n_{\text{h}}} \sum_{\ell \in n_{\text{h}}} \sum_{\omega_i \in \Omega}  (a_{\text{v}} [e^{b_{\text{v}} \Delta_{\text{v},\ell}(\omega_i,\theta_{k})}-1]),
    \end{aligned}
\end{equation}
in which the scalar coefficients $a_{\text{v}}$, $b_{\text{v}}$ are chosen based on how heavily violations are to be penalized.

The total cost associated with $\mbs{\theta}_k$ at iteration $k$ is the sum of both constituent parts in Eqs.~\eqref{eqn: cost sens db diff} and~\eqref{eqn: cost sens max}, defined as
\begin{equation} \label{eqn: cost sens total}
    \begin{aligned}
        f_{\text{total}}(\mbs{\theta}_{k}) = f_{\text{d}}(\mbs{\theta}_k)+f_{\text{v}}(\mbs{\theta}_k).
    \end{aligned}
\end{equation}

\subsection{Enforcing Robust Stability} \label{sec: robust stability}

Robust stability of the closed-loop system is enforced using coprime factorizations and a constraint derived from Cauchy's Argument Principle.

A stable state-space right coprime factorization for the $n$-output discrete-time controller is
$\mathbf{K}_{n\times1}(z) = \mathbf{X}_{n\times1}(z) Y^{-1}_{1\times1}(z)$.
The stable frequency-response left coprime factorization for the discrete-sampled $n$-stage plant for head $\ell$ is
$\mathbf{G}_{n\times1,\ell}(\omega) = M^{-1}_{1\times1}(\omega) \mathbf{N}_{1\times n,\ell}(\omega)$.
The HDD's VCM typically includes a double-integrator, which is accounted for in the formation of stable left coprime factors through the factorization
\begin{equation} \label{eqn: plant DI coprime factors}
    \mathbf{N}_{\ell}(\omega) = \left( \frac{e^{j\omega T_{\text{s}}}-1}{e^{j\omega T_{\text{s}}}}\right)^2 \mathbf{G}_{\ell}(\omega), \quad
    M(\omega) = \left( \frac{e^{j\omega T_{\text{s}}}-1}{e^{j\omega T_{\text{s}}}}\right)^2.
\end{equation}

The closed-loop transfer matrices (from all possible inputs to outputs) contain numerators that are linear combinations of the factors $\mathbf{X}(z)$, $Y(z)$, $\mathbf{N}_{\ell}(\omega)$, and $M(\omega)$, while sharing the same denominator. 
This common denominator term is defined as
\begin{equation} \label{eqn: CL Den D}
    \begin{aligned}
        D_{\ell}(\omega)=M(\omega)Y(e^{j\omega T_{\text{s}}})+\mathbf{N}_{\ell}(\omega)\mathbf{X}(e^{j\omega T_{\text{s}}}).
    \end{aligned}
\end{equation}

Based on the plant and controller coprime factorizations, the factors $\mathbf{X}(z)$, $Y(z)$, $\mathbf{N}_{\ell}(\omega)$, and $M(\omega)$ (and therefore also $D_{\ell}(\omega)$) 
all have poles strictly inside the unit disk. Closed-loop stability holds through Cauchy's Argument Principle if and only if $D_{\ell}(\omega)$ maintains net zero clockwise encirclements for $\omega \in [\omega_1,\omega_{N_\Omega}]$.

\begin{figure}
    \centering
    \includegraphics[width=0.9\linewidth]{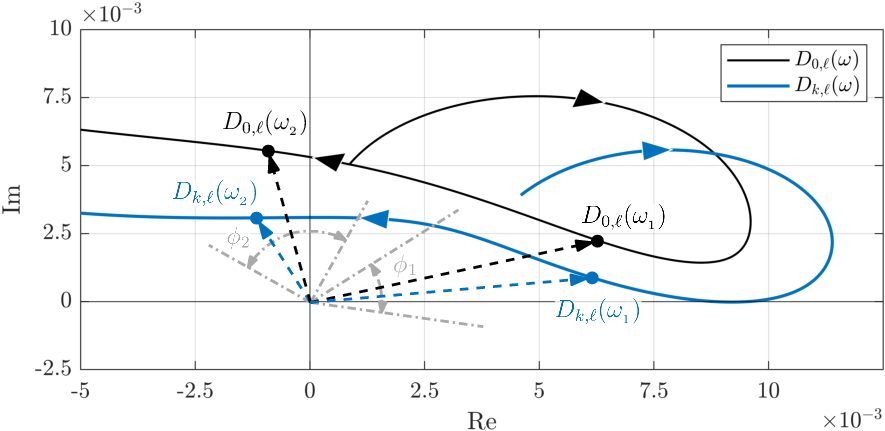}
    \vspace{-6pt}
    \caption{Illustration of the robust stability constraint.}
    \vspace{-10pt}
    \label{fig:complex constraint placeholder}
\end{figure}

With an initially robustly stabilizing $D_{0,\ell}(\omega)$, net zero encirclements is enforced for each $\omega_{i}$ and head $\ell$ by constraining the unwrapped phase deviation at iteration $k$ by
\begin{equation} \label{eqn: D Phase Constraint}
    \begin{aligned}
        \left| \angle_{\text{u}} D_{k,\ell}(\omega_{i}) -\angle_{\text{u}} D_{0,\ell}(\omega_{i}) \right| \leq \phi_{i} < 180^{\circ},
    \end{aligned}
\end{equation}
where $\mbs{\phi} = \bbm \phi_1 & \phi_2 & \dots & \phi_{N_\Omega} \ebm^\top \in (0^{\circ}, 180^{\circ})^{N_\Omega}$ defines the maximum allowable phase shift, as shown in Fig.~\ref{fig:complex constraint placeholder}. With $\phi_i$ below $180^{\circ}$, the line connecting $D_{0,\ell}(\omega_{i})$ and $D_{k,\ell}(\omega_{i})$ never passes through the origin. Restrictive bounds at the endpoints of $\Omega$ prevent large phase shifts where $D_{k,\ell}(\omega)$ approaches the real axis.
Inter-sample deviations may pass through the origin if $|D_{k,\ell}(\omega)|$ is small. To preserve robust stability, a minimum disk gain constraint is enforced at frequency $\omega_i$, at iteration $k$, for head $\ell$ as
\begin{equation} \label{eqn: D disk constraint}
    \begin{aligned}
        \left| D_{k,\ell}(\omega_{i}) \right| \geq \gamma_{\text{D}} \cdot k_{\text{min}}
    \end{aligned}
\end{equation}
where $k_{\text{min}}=\min_{\ell,i} \left| D_{0,\ell}(\omega_{i}) \right|$ is the minimum gain over all heads and $0<\gamma_{\text{D}}\leq1$. Choosing $\gamma_{\text{D}}$ sufficiently large relative to the frequency spacing in $\Omega$ prevents inter-sample violations of $D_{k,\ell}(\omega)$ from bridging $\gamma_{\text{D}} \cdot k_{\text{min}}$, guaranteeing net zero encirclements.

\subsection{Feasibility Constraints, Optimization Logic, and Implementation} \label{ssec: optimization logic}

A maximum gain constraint on each transfer function of $\mathbf{K}(z)$ is required to maintain implementable HDD controllers. 
These constraints are often formulated as step-down piecewise functions or low-pass filters~\cite{skogestad2005_multivariablech9}.
This constraint on $\mathbf{K}(z)$ at frequency $\omega_i$ is formulated as
\begin{equation} \label{eqn: controller gain constraint}
    |\mathbf{K}(e^{j\omega_i T_{\text{s}}} )|_{\text{dB}} \leq \bbm K_{\text{max,vcm}}(\omega_i) & K_{\text{max,pzt}}(\omega_i) \ebm^{\trans}.
\end{equation}

To keep the HDD controller design feasible throughout the zeroth-order algorithm, we ensure that $\mbs{\theta}_{k+1}$ does not violate any of the robust stability or controller constraints. 
Given that $\mbs{\theta}_k$ satisfies the constraints in Eqs.~\eqref{eqn: D Phase Constraint},~\eqref{eqn: D disk constraint}, and~\eqref{eqn: controller gain constraint}, then a candidate $\tilde{\mbs{\theta}}_{k+1}$ is generated by the zeroth-order iterative step in Section~\ref{sec: zeroth order optimization}. If $\tilde{\mbs{\theta}}_{k+1}$ violates any of these constraints, it is rejected, and a new candidate is generated. This process repeats until a valid candidate is found, which is then accepted as the next state $\mbs{\theta}_{k+1} = \tilde{\mbs{\theta}}_{k+1}$.

Explicit termination criteria is necessary to define for this zeroth-order algorithm, as there are no formal guarantees regarding convergence or execution time~\cite{nesterov2017_randomZO, liu2020_ZOsurvey, ghadimi2013_firstandzerothorder}. 
To address this and identify diminishing returns in $f_{\text{total}}$, a tolerance-based sliding-window stopping condition is implemented to terminate the process once improvements fall below a defined margin.
The termination condition is facilitated by monitoring the history of valid steps. Given a window size $N_{\text{w}}$, define $\mu_{\text{curr}}$ as the average return of the latest $N_{\text{w}}$ valid steps, and $\mu_{\text{prev}}$ as the average return of the $N_{\text{w}}$ valid steps prior to that. The algorithm terminates as converged when
\begin{equation} \label{eqn: tolerance condition}
    \begin{aligned}
        \left| \mu_{\text{curr}}-\mu_{\text{prev}} \right| <  a_{\text{tol}}+r_{\text{tol}}\left|  \mu_{\text{prev}} \right|,
    \end{aligned}
\end{equation}
where $a_{\text{tol}}$ and $r_{\text{tol}}$ denote absolute and relative tolerances, respectively.
A maximum consecutive invalid step condition is required to prevent algorithmic stalling when the search space is highly constrained. For iteration $k$, denote the number of consecutive invalid $\tilde{\mbs{\theta}}_{k+1}$ as $n_{\text{IV}}$.
The algorithm terminates without convergence when $n_{\text{IV}} \geq N_{\text{IV}}$, where $N_{\text{IV}}$ denotes the maximum allowable consecutive invalid candidate steps.

The complete zeroth-order refinement algorithm is executed via the iterative procedure detailed in Algorithm~\ref{alg: ZOO}.
Many distinct, independently seeded trials of this algorithm can be executed in parallel to evaluate the stochastic zeroth-order exploration, local minima, and convergence rates.

\begin{algorithm}
\caption{Zeroth-Order Optimization Controller Refinement}
\label{alg: ZOO}
\begin{algorithmic}[1]

\State \textbf{Initialization:} Define the initial $\mu$-synthesis controller parameters with modifiable set $\mbs{\theta}_{0}$.

\State \textbf{Zeroth-Order Evaluation Step:} Generate a candidate $\tilde{\mbs{\theta}}_{k+1}$ following Eqs.~\ref{eqn: grad est},~\ref{eqn: step update}, and~\ref{eqn: cost sens total}.

\State \textbf{Constraint Validity Check:} Evaluate the candidate update against the hard constraints by checking the
    \Statex \hspace{0.5cm} \textbf{a.} maximum phase change constraint (Eq.~\eqref{eqn: D Phase Constraint}),
    \Statex \hspace{0.5cm} \textbf{b.} maximum disk constraint (Eq.~\eqref{eqn: D disk constraint}),
    \Statex \hspace{0.5cm} \textbf{c.} maximum controller gain constraints (Eq.~\eqref{eqn: controller gain constraint}).

\noindent If any constraint in (a), (b), or (c) is violated, reject $\tilde{\mbs{\theta}}_{k+1}$ and return to Step 2 to generate a new $\tilde{\mbs{\theta}}_{k+1}$ and increment the attempted $\tilde{\mbs{\theta}}_{k+1}$, in $n_{\text{V}}$. Otherwise, accept the update by setting $\mbs{\theta}_{k+1} = \tilde{\mbs{\theta}}_{k+1}$ and increment the counter $k$.

\State \textbf{Stopping Condition:} If the step was rejected and $n_{\text{V}} \geq N_{\text{V}}$, the algorithm has not converged and terminate. Otherwise, if the step update was accepted, update the sliding window metrics $\mu_{\text{curr}}$ and $\mu_{\text{prev}}$ (Eq.~\eqref{eqn: tolerance condition}). If this combined tolerance condition is met, the algorithm has converged and terminate.

\end{algorithmic}
\end{algorithm}

\section{Controller Refinement Tests and Analysis} \label{sec: Results}

\subsection{Controller Initialization and System Factorization}

The results presented in this section use the benchmark dual-stage HDD data from~\cite{atsumi2019_benchmark}. Experimentally measured HDD data can directly be used, with consideration for drive-specific controller-plant definitions in the system factorization.
The discrete sampling time $T_{\text{s}}=19.84$ $\mu$s is used with no multirate factor. Head-to-head variation in this data is due to operational temperature and PZT gain modification.

The initializing controller, $\mathbf{K}_0(z)=\bbm K_{\text{vcm,0}}(z) \ K_{\text{pzt,0}}(z) \ebm^\trans$, is designed using $\mu$-synthesis. To bound the measured VCM and PZT plant data across all frequencies $\omega_i \in \Omega$, additive uncertainty weights are formulated as 6th- and 5th-order transfer functions, respectively. The resultant 98th-order $\mu$-synthesis controller is reduced to 22nd-order using balanced reduction and ensured to have $\mu<1$. 
The composition of $\mbs{\theta}_0$ is chosen to be the the discrete poles and zeros of $\mathbf{K}_0(z)$. These modes are normalized by their respective DC gain, from which the real and imaginary components are vectorized. The number of complex conjugate and strictly real modes are preserved and coupled as initially defined. 

The benchmark system includes a single discrete integrator, $K_{\text{int}}(z)=\frac{1}{z-1}$, cascaded with $K_{\text{vcm}}$. At each iteration $k$, $\mathbf{K}_k(z)$ is reconstructed from $\mbs{\theta}_k$ and subsequently augmented with $K_{\text{int}}(z)$ for the robust stability analysis as $\bar{\mathbf{K}}_k(z) = \text{diag}\{K_{\text{int}}(z),I\} \mathbf{K}_k(z)$.
The right coprime factorization is then performed on $\bar{\mathbf{K}}_k(z)$ via the \texttt{rncf} function in the MATLAB Robust Control Toolbox~\cite{matlab_robustcontroltoolbox}, yielding $\bar{\mathbf{K}}_{k}(z) = \bar{\mathbf{X}}_{k}(z) \bar{Y}^{-1}_{k}(z)$. The left coprime plant factors, $\mathbf{N}_{\ell}(\omega)$ and $M(\omega)$, are obtained using the double integrator in Eq.~\eqref{eqn: plant DI coprime factors}. The augmented closed-loop sensitivity at iteration $k$ and head $\ell$ is given by $\bar{S}_{k,\ell}(\omega) = \frac{1}{1+\mathbf{G}_{\ell}(\omega)\bar{\mathbf{K}}_{k}(e^{j\omega T_{\text{s}}})}$, and augmented denominator term is defined as $\bar{D}_{k,\ell}(\omega)=M(\omega)\bar{Y}_{k}(e^{j\omega T_{\text{s}}})+\mathbf{N}_{\ell}(\omega)\bar{\mathbf{X}}_{k}(e^{j\omega T_{\text{s}}})$.

\subsection{Sensitivity Weighting, Robustness Constraints, and Zeroth-Order Algorithm Parameters}

\begin{figure}
    \centering
    \includegraphics[width=0.9\linewidth]{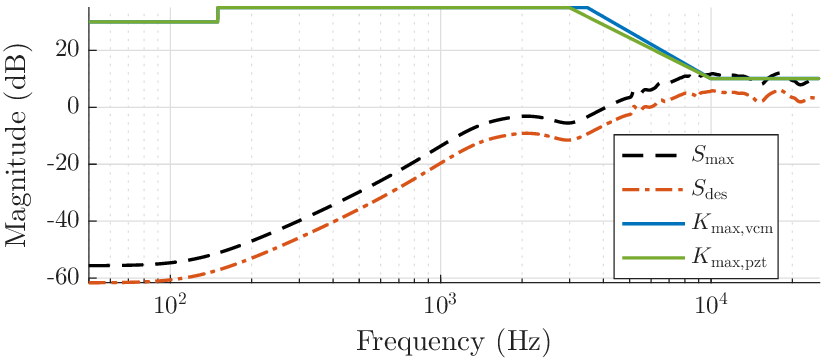}
    \vspace{-6pt}
    \caption{Plot of $S_{\text{max}}$, $S_{\text{des}}$, $K_{\text{max,vcm}}$, and $K_{\text{max,pzt}}$.}
    \label{fig:Sens_VCM_PZT Weights All}
\end{figure}

The baseline desired sensitivity $S_{\text{des}}(\omega_i)$ is derived from the average magnitude of $\bar{S}_{0,\ell}(\omega_i)$ over all heads at each $\omega_i$. The baseline maximum sensitivity $S_{\text{max}}(\omega)$ is formed by uniformly shifting $S_{\text{des}}(\omega)$ by +6 dB. Both $S_{\text{des}}(\omega)$ and $S_{\text{max}}(\omega)$ are shown in Figure~\ref{fig:Sens_VCM_PZT Weights All}.
The baseline frequency-based weight $W(\omega)$ in Eq.~\eqref{eqn: cost sens db diff} is defined for the to span three distinct frequency bands with boundaries defined at 1 kHz and 4.5 kHz, with equal distribution to ensure equal cost penalization.
Maximum controller gain hard constraints, $K_{\text{max,vcm}}(\omega)$ and $K_{\text{max,pzt}}(\omega)$, are defined using linearly-connected piecewise envelopes (Fig.~\ref{fig:Sens_VCM_PZT Weights All}).

The robust stability phase constraint (Eq.~\eqref{eqn: D Phase Constraint}) vector $\mbs{\phi}$ is a linear interpolation between selected frequency and phase change limits over each $\omega_i \in \Omega$. Table~\ref{table:disk constraint specs} outlines these key points. 
The minimum disk gain constraint scaling factor (Eq.~\eqref{eqn: D disk constraint}) is set to $\gamma_{\text{D}}=0.5$.

\begin{table}[!t]
        \vspace{-0.1pt}
	\caption{Frequency points and phase constraint angles.}
	\label{table:disk constraint specs}
\centering
	\begin{tabular}{l c c c c}
		\toprule
		\textbf{Frequency Point (Hz)} & 10 & 500 & 24,000 & $\frac{1}{2T_{\text{s}}}$\\
		\midrule
		\textbf{Phase Constraint (deg)} & 45 & 160 & 160 & 20\\
		\bottomrule
	\end{tabular}
 \vspace{-10pt}
\end{table}

For the zeroth-order optimization, the iteration parameters are configured to be $\alpha=10^{-8}$ and $\epsilon=10^{-8}$. The maximum sensitivity penalty coefficients, $a_{\text{v}}$ and $b_{\text{v}}$ in Eq.~\ref{eqn: cost sens max}, are set to 300 and 0.75, respectively. These magnitudes are explicitly set to ensure the numerical conditioning of $\mbs{\theta}$ and balance the gradient estimates in Eq.~\ref{eqn: cost sens total}. 
The stopping condition evaluates convergence over a sliding window of $N_{\text{w}} = 100$ valid steps. Both the tolerances, $a_{{\text{tol}}}$ and $r_{{\text{tol}}}$, are both set to be $5 \times 10^{-11}$.
The maximum number of consecutive invalid attempts are set to $n_{\text{IV}}=10^3$.

\subsection{Test Scenarios and Implementation}

The proposed zeroth-order optimization algorithm is evaluated across 4 test scenarios representing practical controller refinement strategies:
\begin{enumerate}
    \item \textbf{Test 1: Baseline Objective:} There are no modifications to this test from the baseline conditions.
    \item \textbf{Test 2: $S_{\text{des}}$ Notch and Weighting:} A gain notch is applied to $S_{\text{des}}$ at 2 kHz with numerator and denominator damping ratios of 0.2 and 0.4, respectively. The weight $W(\omega)$ relatively scales the middle frequencies (1 kHz to 4.5 kHz) equal to that of the number of frequency samples not in this region.
    \item \textbf{Test 3: $S_{\text{max}}$ Notch:} A gain notch is applied to $S_{\text{max}}$ at 2 kHz with numerator and denominator damping ratios of 0.2 and 0.4, respectively.
    \item \textbf{Test 4: $S_{\text{max}}$ Gain Ceiling:} A gain ceiling is applied to $S_{\text{max}}$ at 6 dB.
\end{enumerate}

All four tests are conducted using the Minnesota Supercomputing Institute, each with 100 parallel trials. Each trial is allocated a single CPU node with 8 GB of memory, bounded by a 12 hour time limit, and an absolute algorithm limit of 500,000 iterations. To address reproducibility, the Mersenne Twister generator is explicitly seeded by the trial index number.

\subsection{Algorithm Test Results}

\begin{figure}[t!]
\centering

\begin{subfigure}{0.88\linewidth}
    \centering
    \includegraphics[width=\linewidth]{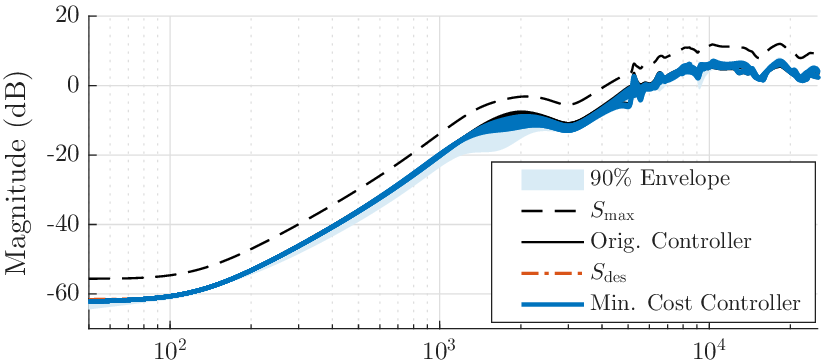}
    \caption{Test 1}
    \label{fig:sens1}
\end{subfigure}

\vspace{-2pt}

\begin{subfigure}{0.88\linewidth}
    \centering
    \includegraphics[width=\linewidth]{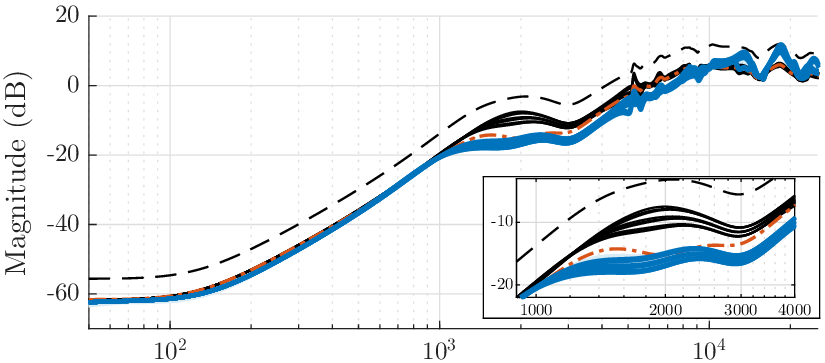}
    \caption{Test 2}
    \label{fig:sens2}
\end{subfigure}

\vspace{-2pt}

\begin{subfigure}{0.88\linewidth}
    \centering
    \includegraphics[width=\linewidth]{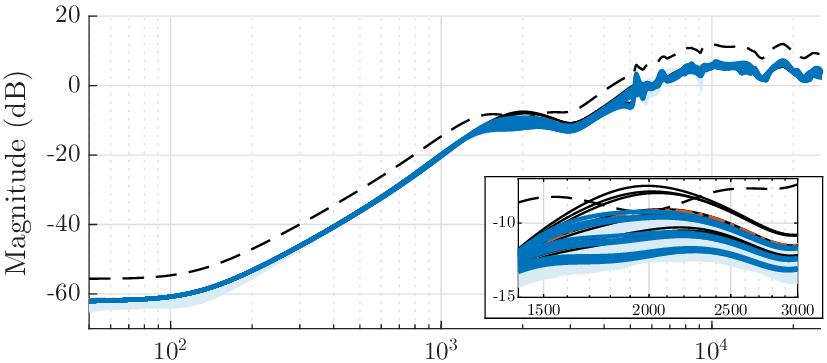}
    \caption{Test 3}
    \label{fig:sens3}
\end{subfigure}

\vspace{-2pt}

\begin{subfigure}{0.88\linewidth}
    \centering
    \includegraphics[width=\linewidth]{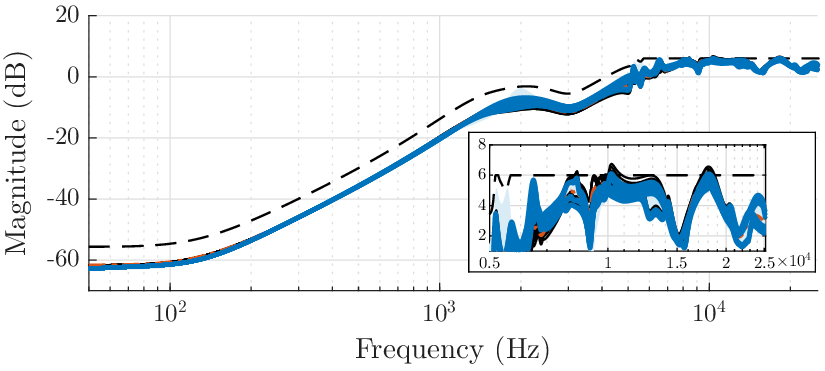}
    \caption{Test 4}
    \label{fig:sens4}
\end{subfigure}
\vspace{-6pt}
\caption{Sensitivity plots of the four tests with original and minimum-cost sensitivities, desired and maximum bounds, and the 5th through 95th percentile region.} 
\label{fig:SensPlots} 
\vspace{-10pt}
\end{figure}

Figure \ref{fig:SensPlots} presents the closed loop sensitivity profiles across all four tests, where each test displays four distinct curves: the original sensitivity ($\mu$-synthesis), the minimum-cost controller sensitivity, the desired sensitivity ($S_{\text{des}}$), and the maximum sensitivity ($S_{\text{max}}$). 
The minimum-cost controller is calculated to be that of lowest cost, $f_{\text{total}}$, among all converged controllers in that test.
The shaded region represents the 5th through 95th percentile in which all final sensitivities exist.

Of the 100 parallel trials for each of the four tests, the number of converged trials within the computational conditions are 9, 31, 13, and 2, respectively, indicating the stochastic variance across each cost formulations.
The first test (Fig. \ref{fig:sens1}) does not prioritize any additional responses onto the baseline weighting and coefficients. 
The resulting minimum-cost sensitivity response lowered between 1 kHz and 6 kHz, without strong accentuated modes. There is a consistent range around the original sensitivity among the frequency grid, which shows the capability of the algorithm to find the controller design space.
The second (Fig. \ref{fig:sens2}) and third (Fig. \ref{fig:sens3}) tests both have increased weighting in the mid-frequency region. By increasing the cost weight between 1 kHz and 4.5 kHz by a factor of 9 and applying a gain notch in the second test, the minimum-cost sensitivity (and all responses) is lowered by at most 9.9 dB at 1.8 kHz, well below the $S_{\text{des}}$.
The minimum-cost sensitivity in the third test successfully lowered the entire range of responses, notably below the 2 kHz notch applied to $S_{\text{max}}$.
The fourth test (Fig. \ref{fig:sens4}) found success in lowering the sensitivity violations of the $S_{\text{max}}$ 6 dB ceiling. 

\begin{figure}
    \centering
    \includegraphics[width=0.7\linewidth]{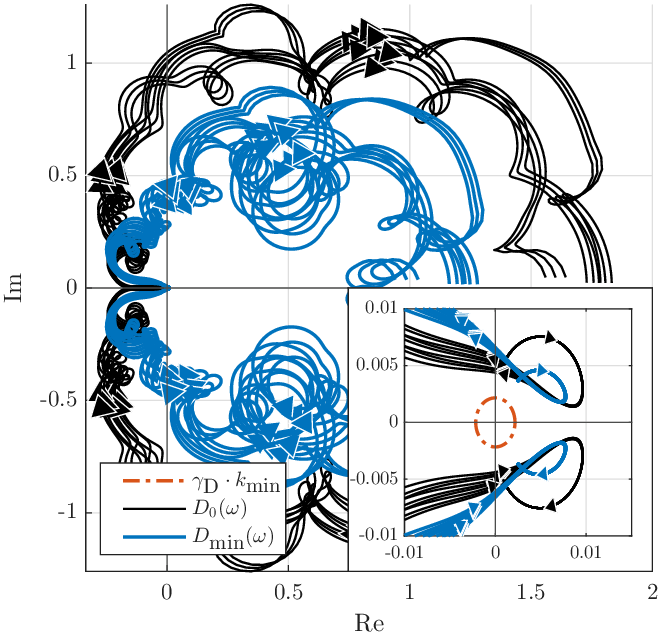}
    \vspace{-6pt}
    \caption{Complex plot of $D_0(\omega)$, the minimum-cost from Test 2 $D_{\text{min}}(\omega)$, and $\gamma_{\text{D}} \cdot k_{\text{min}}$.}
    \label{fig:Complex Plot Results}
    \vspace{-10pt}
\end{figure}

The zeroth-order optimization algorithm ensures robust stability in all valid controllers, where in all four tests every valid controller strictly satisfies the maximum phase constraint $\phi$ (Eq.~\eqref{eqn: D Phase Constraint}) and maintains zero encirclements of the complex origin. Figure~\ref{fig:Complex Plot Results} shows the complex plot of $D_0(\omega)$ (from $\mathbf{K}_0$) and $D_{\text{med}}(\omega)$ (from the minimum-cost controller of Test 2). Furthermore, all tests satisfy the complex disk constraint (Eq.~\eqref{eqn: D disk constraint}).

\begin{figure}[t]
\centering

\begin{subfigure}{0.88\linewidth}
    \centering
    \includegraphics[width=\linewidth]{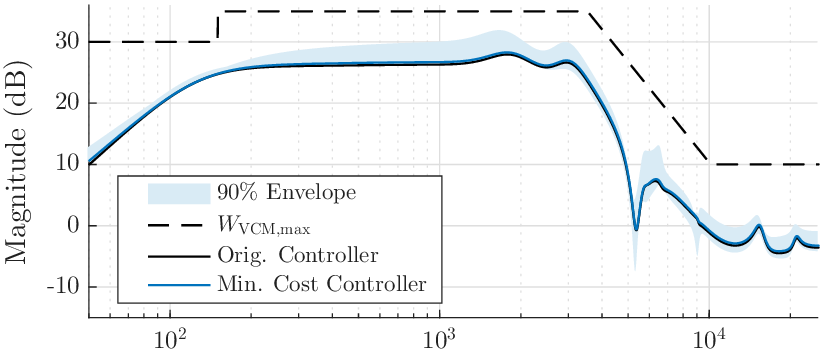}
    \caption{VCM Test 1}
    \label{fig:VCM1}
\end{subfigure}

\vspace{2pt}

\begin{subfigure}{0.88\linewidth}
    \centering
    \includegraphics[width=\linewidth]{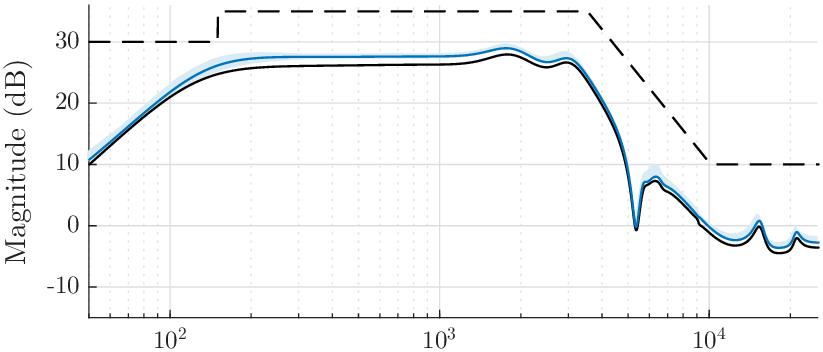}
    \caption{VCM Test 2}
    \label{fig:VCM2}
\end{subfigure}

\vspace{2pt}

\begin{subfigure}{0.88\linewidth}
    \centering
    \includegraphics[width=\linewidth]{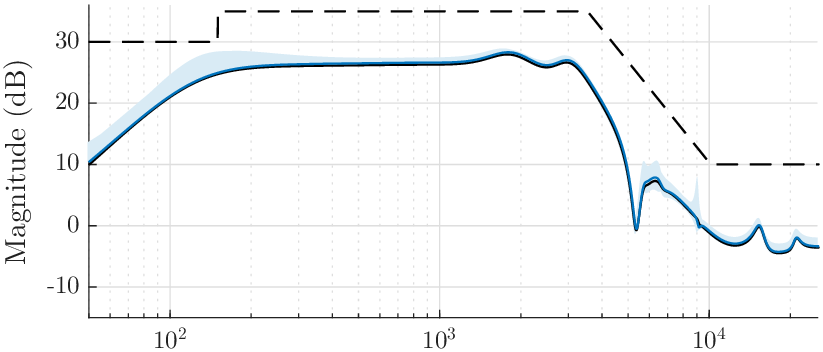}
    \caption{VCM Test 3}
    \label{fig:VCM3}
\end{subfigure}

\vspace{2pt}

\begin{subfigure}{0.88\linewidth}
    \centering
    \includegraphics[width=\linewidth]{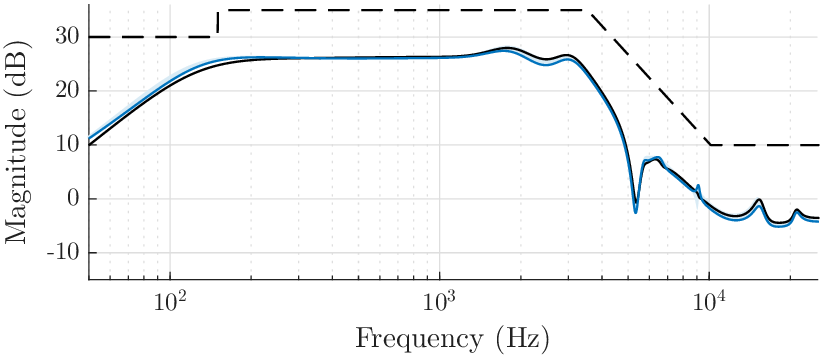}
    \caption{VCM Test 4}
    \label{fig:VCM4}
\end{subfigure}
\vspace{-6pt}
\caption{VCM controllers from the four tests with the original and minimum-cost controller responses, maximum gain bound, and the 5th through 95th percentile region.} 
\label{fig:VCMPlots} 
\end{figure}

\begin{figure}[t]
\centering

\begin{subfigure}{0.88\linewidth}
    \centering
    \includegraphics[width=\linewidth]{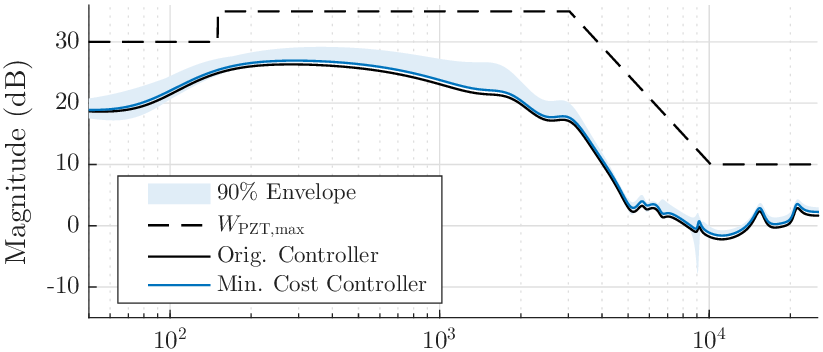}
    \caption{PZT Test 1}
    \label{fig:PZT1}
\end{subfigure}

\vspace{2pt}

\begin{subfigure}{0.88\linewidth}
    \centering
    \includegraphics[width=\linewidth]{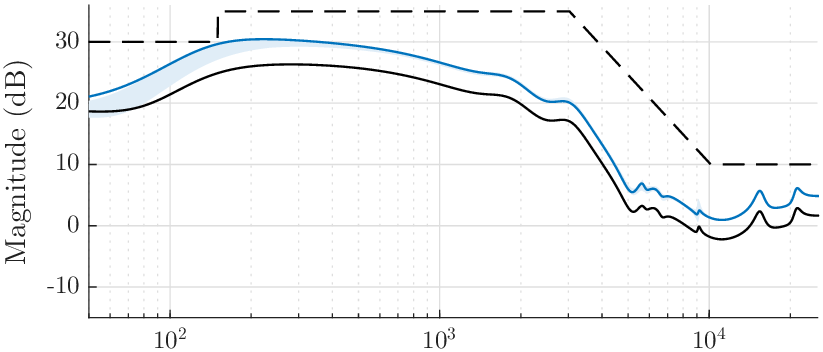}
    \caption{PZT Test 2}
    \label{fig:PZT2}
\end{subfigure}

\vspace{2pt}

\begin{subfigure}{0.88\linewidth}
    \centering
    \includegraphics[width=\linewidth]{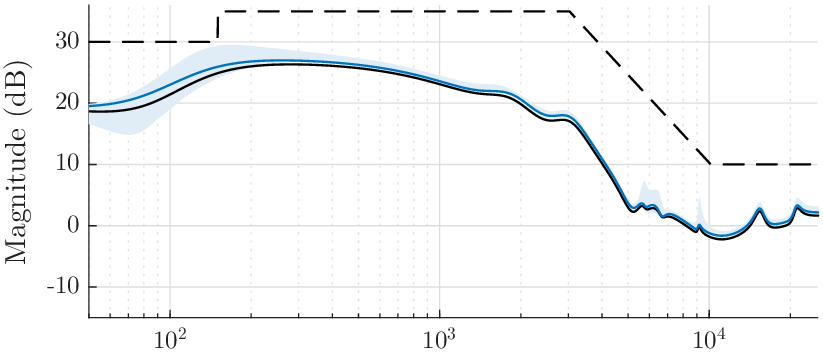}
    \caption{PZT Test 3}
    \label{fig:PZT3}
\end{subfigure}

\vspace{2pt}

\begin{subfigure}{0.88\linewidth}
    \centering
    \includegraphics[width=\linewidth]{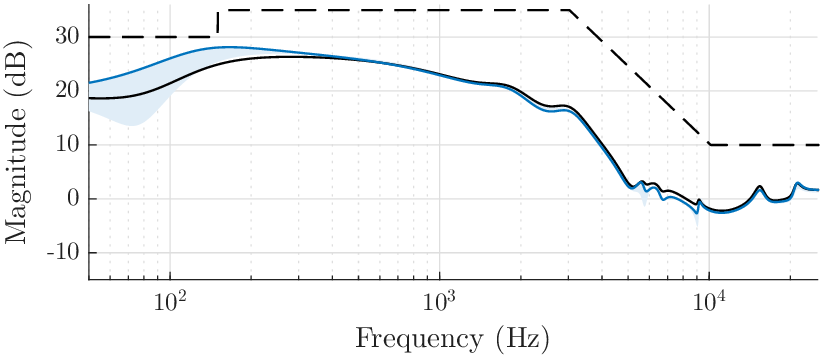}
    \caption{PZT Test 4}
    \label{fig:PZT4}
\end{subfigure}
\vspace{-6pt}
\caption{PZT controllers from the four tests with the original and minimum-cost controller responses, maximum gain bound, and the 5th through 95th percentile region.} 
\label{fig:PZTPlots} 
\end{figure}

The terminal controller from the tests are shown in Fig.~\ref{fig:VCMPlots} for the VCM actuator and Fig.~\ref{fig:PZTPlots} for the PZT actuator. Each plot displays three distinct curves: the original controller gains, the minimum-cost controller (calculated from the respective sensitivities), and the respective piecewise maximum gain bounds. The shaded region represents the 5th through 95th percentiles in which all VCM and PZT controller gain responses exist. 
The resultant controllers of all four tests satisfy the maximum gain constraint in both VCM and PZT. In tests 1, 2, and 3, there are gain increases across the majority of the frequency range to compensate for their respective lowered sensitivities.
In test 4, the minimum-cost VCM and PZT controller gains have been slightly lowered above 10 kHz, with the least convincing difference of all the tests.

\section{Conclusion and Future Work}

Through testing in four distinct controller refinement scenarios, the proposed zeroth-order optimization algorithm lowered the closed-loop sensitivity response of all parallelized runs to satisfy the maximum sensitivity soft constraint. Each converged controller-plant system maintained zero encirclements of the complex origin through the robust stability phase constraint, while staying within feasible controller gain bounds, demonstrating applicability for practical HDD tuning.
The natural extension of this work is to modify the robust stability gain and phase constraint to extend the valid controller design space, and to apply this refinement algorithm to dynamically-complex triple-stage HDDs.

\section{Acknowledgments}

Support for this work was provided by Seagate Technology
through the University of Minnesota’s Center for Micro-magnetics
and Information Technologies (MINT). 

\vspace{-6pt}
\section*{Conflict of Interest}
\vspace{-0.5pt}
The authors declare that there is no conflict of interest.

\vspace{-6pt}
\section*{Data Availability Statement}
\vspace{-0.5pt}
The data that support the findings of this study are available from the corresponding author upon reasonable request.

\vspace{-6pt}
\bibliographystyle{asmejour}
\bibliography{bib_final}

\end{document}